\documentclass[aps,prd,twocolumn,superscriptaddress,nofootinbib,floatfix]{revtex4-2}

\usepackage{amsmath,amssymb}
\usepackage{graphicx}
\usepackage{xcolor}
\usepackage[colorlinks=true,linkcolor=blue,citecolor=blue,urlcolor=blue]{hyperref}

\graphicspath{{figures/}}

\begin{document}

\title{Mapping neutrino effective properties beyond ordinary matter:\texorpdfstring{\\}{ } \texorpdfstring{$\mu$--$\tau$}{mu-tau} interchange symmetry and the \texorpdfstring{$\delta_{CP}$}{delta-CP} phase}

\author{G.~A.~Valdiviesso}
\email[Contact author: ]{gustavo.valdiviesso@unifal-mg.edu.br}
\affiliation{Instituto de Ci\^encia e Tecnologia, Universidade Federal de Alfenas (UNIFAL-MG), Rodovia Jos\'e Aur\'elio Vilela 11999, 37715-400 Po\c{c}os de Caldas, MG, Brazil}

\date{\today}

\begin{abstract}
A background medium changes the neutrino's effective mass splittings, mixing and CP violation through the Mikheyev--Smirnov--Wolfenstein (MSW) effect. For ordinary matter the potential acts on the electron flavor only, and the effective parameters are known along a single line of the space of backgrounds. Media in which the muon- and tau-flavor potentials are both sizable and different, such as hot plasmas containing muons, muonized proto-neutron stars, or non-standard interactions, lie off that line. We map the effective squared-mass splittings, mixing amplitudes and Jarlskog invariant over the full plane of flavor-diagonal potentials $(a_\mu, a_\tau)$, for both mass orderings, with the NuFIT 6.1 global fit as vacuum input, using the sequential Jacobi diagonalization, which preserves the ordering of the eigensystem across the plane. The plane carries an exact $\mu$--$\tau$ interchange covariance: the map at $(a_\mu, a_\tau)$ for vacuum parameters $(\theta_{23}, \delta_{CP})$ equals the map at $(a_\tau, a_\mu)$ for $(\pi/2 - \theta_{23}, \delta_{CP} + \pi)$. This generalizes the known invariance of $\mu$--$\tau$-symmetric mixing under ordinary matter effects and implies that the asymmetry of every map about the ordinary-matter line is controlled by the $\theta_{23}$ octant and by $\cos\delta_{CP}$ alone. Far from the origin, the resonance loci approach straight lines fixed in closed form by the vacuum Hamiltonian. Ordinary matter is blind to the CP phase $\delta_{CP}$, but elsewhere it matters: within $\lvert a_\mu\rvert, \lvert a_\tau\rvert \le 50$ (in units of $\Delta m^2_{21}/2E$), varying $\delta_{CP}$ changes $\sin^2 2\tilde\theta_{12}$ by more than 0.01 over 84\% of the plane and by more than 0.1 over 18\%.
\end{abstract}

\maketitle

\section{Introduction}
\label{sec:intro}

Neutrino mass eigenstates and their mixing into flavor states are modified by coherent forward scattering, through which the background medium contributes a flavor-dependent potential to the neutrino's dispersion relation~\cite{Wolfenstein:1977ue}. These potentials can enhance or suppress mixing, shift the effective squared-mass splittings, and, when they vary along the trajectory, drive non-adiabatic flavor conversion~\cite{Mikheyev:1985zog}. Collectively these phenomena are known as the MSW effect, and they are well understood for ordinary matter, the electrically neutral baryonic medium of most neutrino sources and detectors, and has been reviewed extensively~\cite{Blennow:2013rca,Smirnov:2016xzf}. Neutrino oscillations could even occur for vacuum-massless states if flavor-changing non-standard interactions were present~\cite{Valle:1987gv,Gonzalez-Garcia:1998ryi}. Although such scenarios are now strongly limited under terrestrial conditions~\cite{MINOS:2013hmj}, the idea that effective neutrino properties are shaped by the medium remains relevant for more general backgrounds.

In ordinary matter the charged-current interaction with electrons gives the electron flavor a potential $V_{CC} = \sqrt2\,G_F n_e$, while neutral-current potentials are common to all flavors and drop out of oscillations. The flavor dependence of the medium then reduces to a single number, and the effective parameters can be written in closed form~\cite{Zaglauer:1988gz,Kimura:2002wd}. Radiative corrections add a small difference between the muon- and tau-flavor potentials, about $5\times10^{-5}$ of $V_{CC}$ in ordinary matter~\cite{Botella:1986wy}. Other media are less simple. In a hot plasma at temperatures of tens of MeV, muons are present and contribute their own charged-current and thermal potentials; charge neutrality ties the muon asymmetry to the electron and neutrino asymmetries, so the muon-flavor potential differs from both the electron- and tau-flavor ones~\cite{Tran:2026muon,Froustey:2026cla}. In the nascent neutron star of a core-collapse supernova, muons are created in large numbers, with net muon fractions up to $Y_\mu \sim 0.05$~\cite{Bollig:2017lki}. Flavor-diagonal non-standard interactions add independent $\mu\mu$ and $\tau\tau$ terms~\cite{Meloni:2009ia,Agarwalla:2015cta,Agarwalla:2021zfr,Xing:2018lob,Choubey:2026smsw}. In all these cases at least two flavor potentials are sizable and different, and the medium is no longer described by one parameter.

For a constant medium, the study of how the effective mass eigenstates, mixing and CP violation depend on the background requires the diagonalization of the Hamiltonian rather than its integration over time. Exact expressions for the eigenvalues of the three-flavor Hamiltonian with arbitrary flavor-diagonal potentials follow from its characteristic cubic, which also shows that for equal muon and tau potentials the eigenvalues and the effective $\theta_{12}$ and $\theta_{13}$ do not depend on the Dirac CP-violating phase $\delta_{CP}$ (written as $\delta$ from here on, for a simpler notation), a result that goes back to the first exact treatments of three-flavor matter effects~\cite{Kneller:2009vd,Zaglauer:1988gz,Krastev:1988yu}. Exact sum rules and perturbative mappings in the presence of general non-standard interactions have been derived~\cite{Meloni:2009ia}. Approximate analytic mappings based on a fixed sequence of Jacobi rotations were obtained for flavor-diagonal non-standard interactions~\cite{Agarwalla:2015cta} and for energy-dependent running with non-standard interactions~\cite{Agarwalla:2021zfr}. Renormalization-group-like differential equations in the matter parameter, together with their invariants, were derived for ordinary matter~\cite{Xing:2018lob}, and compact formulas for $\mu\mu$- and $\tau\tau$-dominated potentials were obtained very recently~\cite{Choubey:2026smsw}. These analytic approaches share one restriction: they either follow one-dimensional paths through the space of backgrounds, or require a single dominant element of the potential matrix. The most recent of these methods is stated to apply only when exactly one element dominates, adding the standard matter term to a $\mu\mu$ or $\tau\tau$ potential leaving large errors~\cite{Choubey:2026smsw}. A global picture of the effective parameters when two flavor potentials compete is missing.

This question has recently become concrete. Two independent studies of primordial lepton asymmetries showed that the potential of the muons that remain in the plasma below about 20~MeV, so far neglected, locks the neutrino flavors until temperatures of about 5~MeV and reshapes the redistribution of asymmetries before nucleosynthesis~\cite{Tran:2026muon,Froustey:2026cla}. In this setting the muon- and tau-flavor potentials differ, and the argument that made earlier results independent of $\delta$ no longer applies~\cite{Froustey:2026cla}. Changing the $\theta_{23}$ octant, or setting $\delta = \pi/2$ or $\pi$, moves the predicted electron-neutrino degeneracy at the nucleosynthesis bounds by up to 9\% and 31\% in one of these studies~\cite{Tran:2026muon}, while the other finds effects at the $10^{-3}$--$10^{-2}$ level for its observables and defers a dedicated CP study~\cite{Froustey:2026cla}. Both point to the same need: knowing where in the space of flavor-diagonal backgrounds $\delta$ and the octant act, and by how much.

To answer it, a numerical approach is needed that both diagonalizes the Hamiltonian and returns the mixing matrix in the Pontecorvo--Maki--Nakagawa--Sakata (PMNS) parametrization~\cite{Pontecorvo:1957qd,Maki:1962mu}, since the ordering of eigenvalues and eigenvectors carries physical meaning. The sequential Jacobi diagonalization (SJD) was designed for this purpose, obtaining eigenvalues and eigenvectors together and keeping their ordering across parameter space~\cite{Valdiviesso:2024sjd}. We use it here to build maps of the effective neutrino properties over the full plane of flavor-diagonal potentials. A note on terminology: in the analytic literature~\cite{Agarwalla:2015cta,Agarwalla:2021zfr,Choubey:2026smsw,Denton:2018fex}, ``Jacobi method'' denotes a fixed, small sequence of rotations chosen to approximately diagonalize the Hamiltonian. The SJD is instead the iterated numerical Jacobi algorithm, run to a prescribed precision, combined with a strategy that transports the eigensystem ordering across parameter space~\cite{Valdiviesso:2024sjd}.

The contributions of this work are:
(i) maps of the effective squared-mass splittings, mixing amplitudes and Jarlskog invariant over the plane $(a_\mu, a_\tau)$, for both orderings, neutrinos and antineutrinos, with the NuFIT 6.1 global fit~\cite{Esteban:2024eli};
(ii) an exact $\mu$--$\tau$ interchange covariance of the plane, which generalizes the known invariance of $\mu$--$\tau$-symmetric mixing under ordinary matter~\cite{Harrison:2002et,Xing:2015fdg} to arbitrary vacuum parameters and arbitrary flavor-diagonal potentials, and shows that the asymmetry of the maps about the ordinary-matter diagonal is controlled by the $\theta_{23}$ octant and by $\cos\delta$;
(iii) maps of the regions of the plane where $\delta$ changes the effective parameters appreciably.
Applications to specific media, including the early-Universe plasma and supernova cores, are left to a forthcoming study.

The paper is organized as follows. Section~\ref{sec:hamiltonian} reviews three-flavor mixing and defines the effective Hamiltonian over the plane of flavor-diagonal potentials. Section~\ref{sec:method} summarizes the numerical method. Section~\ref{sec:symmetries} derives the symmetries of the map. Section~\ref{sec:map} presents the maps, and Sec.~\ref{sec:delta} the regions where $\delta$ acts. Section~\ref{sec:conclusions} concludes. Appendix~\ref{app:validation} collects the validation of the computation against known exact results.

\section{Effective neutrino properties in a flavor-diagonal background}
\label{sec:hamiltonian}

\subsection{Mixing and oscillation in vacuum}

In the three-flavor mixing model, each interacting neutrino $\nu_\ell$, with $\ell = e, \mu, \tau$, is a superposition of the mass eigenstates $\nu_i$, $i = 1, 2, 3$,
\begin{equation}
\lvert\nu_\ell\rangle = \sum_{i=1}^{3} U_{\ell i}\,\lvert\nu_i\rangle ,
\label{eq:mixing}
\end{equation}
where $U$ is the unitary PMNS matrix. Flavor states describe neutrinos at production and detection, which are interaction events; mass states describe free propagation. For ultra-relativistic neutrinos of momentum $p$, the vacuum Hamiltonian in the mass basis is, up to terms proportional to the identity,
\begin{equation}
\mathcal{H}_m = \frac{1}{2p}\,\mathrm{diag}\left(m_1^2, m_2^2, m_3^2\right).
\label{eq:Hm}
\end{equation}
In the standard parametrization, $U = R^{[23]} R^{[13]} R^{[12]}$, with
\begin{align}
R^{[12]} &= \begin{pmatrix} c_{12} & s_{12} & 0 \\ -s_{12} & c_{12} & 0 \\ 0 & 0 & 1 \end{pmatrix}, \quad
R^{[23]} = \begin{pmatrix} 1 & 0 & 0 \\ 0 & c_{23} & s_{23} \\ 0 & -s_{23} & c_{23} \end{pmatrix}, \nonumber\\
R^{[13]} &= \begin{pmatrix} c_{13} & 0 & s_{13}e^{-i\delta} \\ 0 & 1 & 0 \\ -s_{13}e^{i\delta} & 0 & c_{13} \end{pmatrix},
\label{eq:rotations}
\end{align}
where $c_{ij} = \cos\theta_{ij}$, $s_{ij} = \sin\theta_{ij}$ and $\delta$ is the Dirac CP-violating phase. Majorana phases do not affect oscillations and are omitted. The mixing angles are recovered from the moduli of the matrix elements,
\begin{equation}
s_{13}^2 = \lvert U_{e3}\rvert^2, \quad
s_{12}^2 = \frac{\lvert U_{e2}\rvert^2}{1 - \lvert U_{e3}\rvert^2}, \quad
s_{23}^2 = \frac{\lvert U_{\mu 3}\rvert^2}{1 - \lvert U_{e3}\rvert^2},
\label{eq:angles}
\end{equation}
and CP violation is described by the Jarlskog invariant~\cite{Jarlskog:1985ht},
\begin{align}
J &= \mathrm{Im}\left\{U_{\mu 3}\,U^\star_{\mu 2}\,U_{e2}\,U^\star_{e3}\right\} \nonumber\\
  &= \tfrac18\,\sin 2\theta_{12}\,\sin 2\theta_{23}\,\sin 2\theta_{13}\,\cos\theta_{13}\,\sin\delta ,
\label{eq:jarlskog}
\end{align}
which is the same for every appearance channel and invariant under rephasing. The oscillation probability over a baseline $L$ has amplitudes set by the $U_{\ell i}$ and frequencies set by $\Delta m^2_{jk}/2p$, with $\Delta m^2_{jk} = m_j^2 - m_k^2$; the term proportional to $J$ changes sign between neutrinos and antineutrinos and vanishes for survival probabilities.

\subsection{The effective Hamiltonian}

In a medium, coherent forward scattering adds a potential that is diagonal in the flavor basis, $\mathcal{V}_f = \mathrm{diag}(V_e, V_\mu, V_\tau)$, and the Hamiltonian in the flavor basis becomes
\begin{equation}
\tilde{\mathcal{H}}_f = U\,\mathcal{H}_m\,U^\dagger + \mathcal{V}_f ,
\label{eq:Hf}
\end{equation}
where a tilde marks quantities modified by the background. Its diagonalizing transformation $\tilde U$ defines the effective mass eigenstates, and its eigenvalues the effective squared masses,
\begin{equation}
\tilde U^\dagger\,\tilde{\mathcal{H}}_f\,\tilde U = \frac{1}{2p}\,\mathrm{diag}\left(\tilde m_1^2, \tilde m_2^2, \tilde m_3^2\right),
\label{eq:diag}
\end{equation}
with $\tilde U \to U$ when $\mathcal{V}_f \to 0$. For a constant medium, the oscillation probability keeps its vacuum form with $U_{\ell i} \to \tilde U_{\ell i}$ and $\Delta m^2_{jk} \to \Delta\tilde m^2_{jk}$. Specific combinations of potential and energy produce resonances, where an effective mixing amplitude reaches its maximum and the corresponding effective splitting a minimum.

Terms proportional to the identity do not affect oscillations. Subtracting $m_1^2/2p$ from Eq.~\eqref{eq:Hm} and $V_e$ from $\mathcal{V}_f$, and factoring $\Delta m^2_{21}/2p$, the problem becomes dimensionless:
\begin{equation}
\tilde H_f = U\,\mathrm{diag}(0, 1, \alpha)\,U^\dagger + \mathrm{diag}(0, -a_\mu, -a_\tau),
\label{eq:Hdimless}
\end{equation}
with $\alpha = \Delta m^2_{31}/\Delta m^2_{21}$ and
\begin{equation}
a_\ell = \frac{2p\,(V_e - V_\ell)}{\Delta m^2_{21}}, \qquad \ell = \mu, \tau .
\label{eq:aell}
\end{equation}
Normal ordering (NO) corresponds to $\alpha > 0$ and inverted ordering (IO) to $\alpha < 0$. A constant flavor-diagonal background is thus a point of the plane $(a_\mu, a_\tau)$. Ordinary matter lies on the diagonal $a_\mu = a_\tau = a$, with $a = 2pV_{CC}/\Delta m^2_{21} > 0$ for neutrinos. For a fixed composition, $a_\mu/a_\tau$ does not depend on energy or density, so each medium is a ray from the origin whose direction is set by its composition and whose distance from the origin grows with energy and density.

For antineutrinos, $U \to U^\star$ and the potentials change sign, $a_\ell \to -a_\ell$. Potentials that keep their sign for antineutrinos, such as the thermal term of a CP-symmetric plasma, are discussed in the forthcoming application study.

\subsection{Observables}

With the eigenvalues of Eq.~\eqref{eq:Hdimless} written as $\lambda_1, \lambda_2, \lambda_3$ in the PMNS order (so that $\lambda_i \to 0, 1, \alpha$ in vacuum), the effective splittings relative to their vacuum values are
\begin{equation}
\frac{\Delta\tilde m^2_{21}}{\Delta m^2_{21}} = \lambda_2 - \lambda_1, \qquad
\frac{\Delta\tilde m^2_{31}}{\Delta m^2_{31}} = \frac{\lambda_3 - \lambda_1}{\alpha} .
\label{eq:splittings}
\end{equation}
The effective mixing amplitudes follow from Eq.~\eqref{eq:angles} with $U \to \tilde U$:
\begin{align}
\sin^2 2\tilde\theta_{12} &= \frac{4\,\lvert\tilde U_{e1}\rvert^2\lvert\tilde U_{e2}\rvert^2}{\left(1 - \lvert\tilde U_{e3}\rvert^2\right)^2}, \nonumber\\
\sin^2 2\tilde\theta_{13} &= 4\,\lvert\tilde U_{e3}\rvert^2\left(1 - \lvert\tilde U_{e3}\rvert^2\right), \nonumber\\
\sin^2 2\tilde\theta_{23} &= \frac{4\,\lvert\tilde U_{\mu 3}\rvert^2\lvert\tilde U_{\tau 3}\rvert^2}{\left(1 - \lvert\tilde U_{e3}\rvert^2\right)^2}.
\label{eq:amplitudes}
\end{align}
Because $\sin^2 2\tilde\theta_{23}$ cannot distinguish the octant, we also map $\sin^2\tilde\theta_{23} = \lvert\tilde U_{\mu3}\rvert^2/(1 - \lvert\tilde U_{e3}\rvert^2)$. The effective Jarlskog invariant $\tilde J$ follows from Eq.~\eqref{eq:jarlskog} with $U \to \tilde U$. The mapping of the effective quantities over the plane requires that each eigenvalue and eigenvector keep its PMNS label, which a generic diagonalization routine does not guarantee~\cite{Valdiviesso:2024sjd}.

\section{Numerical method}
\label{sec:method}

The maps are computed with the sequential Jacobi diagonalization (SJD), where eigenvalues and eigenvectors are obtained simultaneously and ordering is preserved by comparison with neighboring value on a fine grid~\cite{Valdiviesso:2024sjd}. Each point is diagonalized by the complex Jacobi algorithm with largest-element pivoting, iterated until the off-diagonal norm falls below a prescribed precision $\varepsilon$; the eigenvalues and the full diagonalizing transformation are obtained together. The sequential strategy then carries the PMNS ordering from the vacuum point $(0, 0)$, where it is known exactly, to every point of the plane along short steps, matching eigenvalues and eigenvectors between neighboring points. The convergence, precision and cost of the algorithm have been characterized before and are not repeated here~\cite{Valdiviesso:2024sjd}. The maps of this work use $\varepsilon = 10^{-13}$, measured as the off-diagonal norm relative to the norm of $\tilde H_f$, and transport sub-steps no longer than 5\% of the spacing between neighboring grid points. The grids have $801\times801$ points over the windows $[-500, 500]^2$, $[-50, 50]^2$ and $[-5, 5]^2$, plus a symmetric-logarithmic grid reaching $\lvert a_\ell\rvert = 10^4$ (linear for $\lvert a_\ell\rvert < 10^{-2}$). The diagonal is sampled at 2001 points with $\lvert a\rvert \le 10^3$, and the scans over vacuum parameters of Sec.~\ref{sec:delta} use $401\times401$ grids.

For this problem the ordering is protected in a simple way. The determinant of the commutator of the lepton mass matrices is unchanged by any potential that is diagonal in the flavor basis~\cite{Naumov:1991ju,Harrison:1999df}; for Eq.~\eqref{eq:Hdimless} this invariance reads
\begin{equation}
\tilde J\,(\lambda_2 - \lambda_1)(\lambda_3 - \lambda_1)(\lambda_3 - \lambda_2) = J\,\alpha(\alpha - 1) .
\label{eq:naumov}
\end{equation}
Whenever $J \ne 0$, no two eigenvalues can coincide anywhere in the plane: the levels never cross, and the transported ordering coincides with the ordering by value. Level crossings, where the transport of the ordering becomes indispensable~\cite{Valdiviesso:2024sjd}, occur only for CP-conserving vacua, $\delta = 0$ or $\pi$. We use Eq.~\eqref{eq:naumov} at every point as an independent check of the computation (Appendix~\ref{app:validation}).

\section{Symmetries of the map}
\label{sec:symmetries}

Four exact properties organize the maps. Let $X$ denote any observable of Sec.~\ref{sec:hamiltonian}.

\paragraph{(i) Sign of $\delta$.} Changing $\delta \to -\delta$ replaces $U$ by $U^\star$ and $\tilde H_f$ by $\tilde H_f^\star$. Eigenvalues and moduli $\lvert\tilde U_{\ell i}\rvert$ are unchanged, and $\tilde J$ changes sign. Hence all CP-even observables (splittings and mixing amplitudes) depend on $\delta$ only through $\cos\delta$.

\paragraph{(ii) Neutrinos and antineutrinos.} The antineutrino map at $(a_\mu, a_\tau)$ is the complex conjugate of the neutrino map at $(-a_\mu, -a_\tau)$. The CP-even observables of antineutrinos are therefore those of neutrinos reflected through the origin, and $\tilde J$ changes sign.

\paragraph{(iii) $\mu$--$\tau$ interchange covariance.} Let $P$ be the permutation matrix that exchanges the $\mu$ and $\tau$ rows. For the standard parametrization, one verifies directly that
\begin{multline}
P\,U(\theta_{12}, \theta_{13}, \theta_{23}, \delta) \\
= D_L\,U\!\left(\theta_{12}, \theta_{13}, \tfrac{\pi}{2} - \theta_{23}, \delta + \pi\right) D_R ,
\label{eq:PU}
\end{multline}
with $D_L = \mathrm{diag}(1, -1, -1)$ and $D_R = \mathrm{diag}(1, 1, -1)$. Since $D_R$ commutes with $\mathrm{diag}(0, 1, \alpha)$, $D_L$ commutes with any diagonal potential, and $P\,\mathrm{diag}(0, -a_\mu, -a_\tau)\,P = \mathrm{diag}(0, -a_\tau, -a_\mu)$,
\begin{multline}
P\,\tilde H_f(a_\mu, a_\tau; \theta_{23}, \delta)\,P \\
= D_L\,\tilde H_f\!\left(a_\tau, a_\mu; \tfrac{\pi}{2} - \theta_{23}, \delta + \pi\right) D_L .
\label{eq:PHP}
\end{multline}
The two Hamiltonians have the same eigenvalues, and their effective mixing matrices have the same moduli with the $\mu$ and $\tau$ rows exchanged. Consequently,
\begin{equation}
X(a_\mu, a_\tau; \theta_{23}, \delta) = X\!\left(a_\tau, a_\mu; \tfrac{\pi}{2} - \theta_{23}, \delta + \pi\right)
\label{eq:covariance}
\end{equation}
for the splittings and for every quantity built from the electron row ($\sin^2 2\tilde\theta_{12}$, $\sin^2 2\tilde\theta_{13}$), while $\sin^2\tilde\theta_{23} \to 1 - \sin^2\tilde\theta_{23}$, $\tilde J \to -\tilde J$ and $\tilde\delta \to \tilde\delta + \pi$. Numerically, Eq.~\eqref{eq:covariance} holds to $6\times10^{-15}$ over $10^4$ random points (Appendix~\ref{app:validation}).

\paragraph{(iv) The ordinary-matter diagonal.} For $a_\mu = a_\tau$, the potential is proportional to the identity in the $\mu$--$\tau$ block and commutes with $R^{[23]}$ and with the phase matrix $\mathrm{diag}(1, 1, e^{i\delta})$. Writing $U = R^{[23]} U_{\delta} R^{[13]} U_{\delta}^\dagger R^{[12]}$ with $U_{\delta} = \mathrm{diag}(1, 1, e^{i\delta})$, the Hamiltonian becomes
\begin{multline}
\tilde H_f = R^{[23]} U_{\delta} \left[R^{[13]} R^{[12]}\,\mathrm{diag}(0, 1, \alpha)\,R^{[12]\,T} R^{[13]\,T} \right.\\
\left. + \mathrm{diag}(0, -a, -a)\right] U_{\delta}^\dagger R^{[23]\,T},
\end{multline}
whose inner matrix is real and independent of $\theta_{23}$ and $\delta$. The eigenvalues, the electron row of $\tilde U$, and hence $\sin^2 2\tilde\theta_{12}$ and $\sin^2 2\tilde\theta_{13}$, do not depend on $\theta_{23}$ or $\delta$ on the diagonal, a known property of ordinary matter~\cite{Zaglauer:1988gz,Kneller:2009vd,Krastev:1988yu}. The diagonal is the fixed line of the interchange (iii); only $\tilde\theta_{23}$ and $\tilde\delta$ carry vacuum CP information there, and they are tied together by the Toshev relation~\cite{Toshev:1991ku}, $\sin 2\tilde\theta_{23}\sin\tilde\delta = \sin 2\theta_{23}\sin\delta$.

\paragraph{Relation to $\mu$--$\tau$ symmetry.} When the vacuum mixing is $\mu$--$\tau$ reflection symmetric, $\theta_{23} = \pi/4$ and $\cos\delta = 0$~\cite{Harrison:2002et}, the right-hand side of Eq.~\eqref{eq:covariance} reproduces the left-hand side with $a_\mu$ and $a_\tau$ exchanged. Ordinary matter is known to preserve this symmetry~\cite{Harrison:2002et,Xing:2015fdg}; the corresponding reflection of $\tilde\theta_{23}$ about $\varepsilon_{\mu\mu} = \varepsilon_{\tau\tau}$ has been observed near the ordinary-matter line for a symmetric vacuum with $\theta_{13} = 0$~\cite{Meloni:2009ia}; and the partial $\mu$--$\tau$ asymmetries $\lvert\tilde U_{\mu i}\rvert^2 - \lvert\tilde U_{\tau i}\rvert^2$ have been followed along that line through differential equations in the matter parameter~\cite{Xing:2018lob}. Equation~\eqref{eq:covariance} contains all of these as special cases and holds for any vacuum parameters and any flavor-diagonal potential. Away from the symmetric vacuum, it is a covariance rather than an invariance: it relates two different points of the plane and two different vacua. Defining the reflection asymmetry of an observable,
\begin{equation}
\mathcal{R}_X(a_\mu, a_\tau) \equiv X(a_\mu, a_\tau) - X(a_\tau, a_\mu),
\label{eq:RX}
\end{equation}
at fixed vacuum parameters, Eq.~\eqref{eq:covariance} and property (i) imply that $\mathcal{R}_X$ vanishes identically for $s^2_{23} = 1/2$ and $\cos\delta = 0$, and on the diagonal for any vacuum. Departures of the map from mirror symmetry about the ordinary-matter line therefore measure the breaking of $\mu$--$\tau$ reflection symmetry in vacuum, through the octant of $\theta_{23}$ and through $\cos\delta$. To first order in these breakings one expects
\begin{equation}
\mathcal{R}_X \simeq c^X_1(a_\mu, a_\tau)\left(s^2_{23} - \tfrac12\right) + c^X_2(a_\mu, a_\tau)\,\cos\delta ,
\label{eq:linear}
\end{equation}
with coefficient maps $c^X_{1,2}$ obtained numerically in Sec.~\ref{sec:delta}, where the range of validity of this form is also tested.

\section{The MSW map}
\label{sec:map}

\subsection{Vacuum input}

The vacuum parameters are taken from the NuFIT 6.1 global fit~\cite{Esteban:2024eli}, in its analysis variant including the Super-Kamiokande and IceCube atmospheric data, summarized in Table~\ref{tab:nufit}. The corresponding ratios are $\alpha = 33.32$ (NO) and $\alpha = -31.94$ (IO). In NuFIT 6.1 the normal-ordering best fit lies in the lower octant, $s^2_{23} = 0.470$, for both analysis variants.

\begin{table*}[t]
\caption{Three-flavor oscillation parameters from NuFIT 6.1 (IC24 with SK atmospheric data)~\cite{Esteban:2024eli}: best fit and $3\sigma$ range. $\Delta m^2_{3\ell} \equiv \Delta m^2_{31} > 0$ for NO and $\Delta m^2_{3\ell} \equiv \Delta m^2_{32} < 0$ for IO; for IO, $\Delta\chi^2 = 5.9$ with respect to NO.}
\label{tab:nufit}
\begin{ruledtabular}
\begin{tabular}{lcccc}
Parameter & NO & NO $3\sigma$ & IO & IO $3\sigma$ \\
\hline
$\sin^2\theta_{12}$ & 0.3088 & 0.2893--0.3295 & 0.3088 & 0.2893--0.3295 \\
$\sin^2\theta_{23}$ & 0.470 & 0.435--0.584 & 0.550 & 0.439--0.584 \\
$\sin^2\theta_{13}$ & 0.02248 & 0.02064--0.02418 & 0.02262 & 0.02093--0.02441 \\
$\delta/^\circ$ & 212 & 125--365 & 274 & 203--335 \\
$\Delta m^2_{21}/10^{-5}\,\mathrm{eV}^2$ & 7.537 & 7.236--7.823 & 7.537 & 7.236--7.822 \\
$\Delta m^2_{3\ell}/10^{-3}\,\mathrm{eV}^2$ & $+2.511$ & $+2.450$--$+2.576$ & $-2.483$ & $-2.547$--$-2.421$ \\
\end{tabular}
\end{ruledtabular}
\end{table*}

\subsection{The ordinary-matter line}

\begin{figure}[t]
\includegraphics[width=\columnwidth]{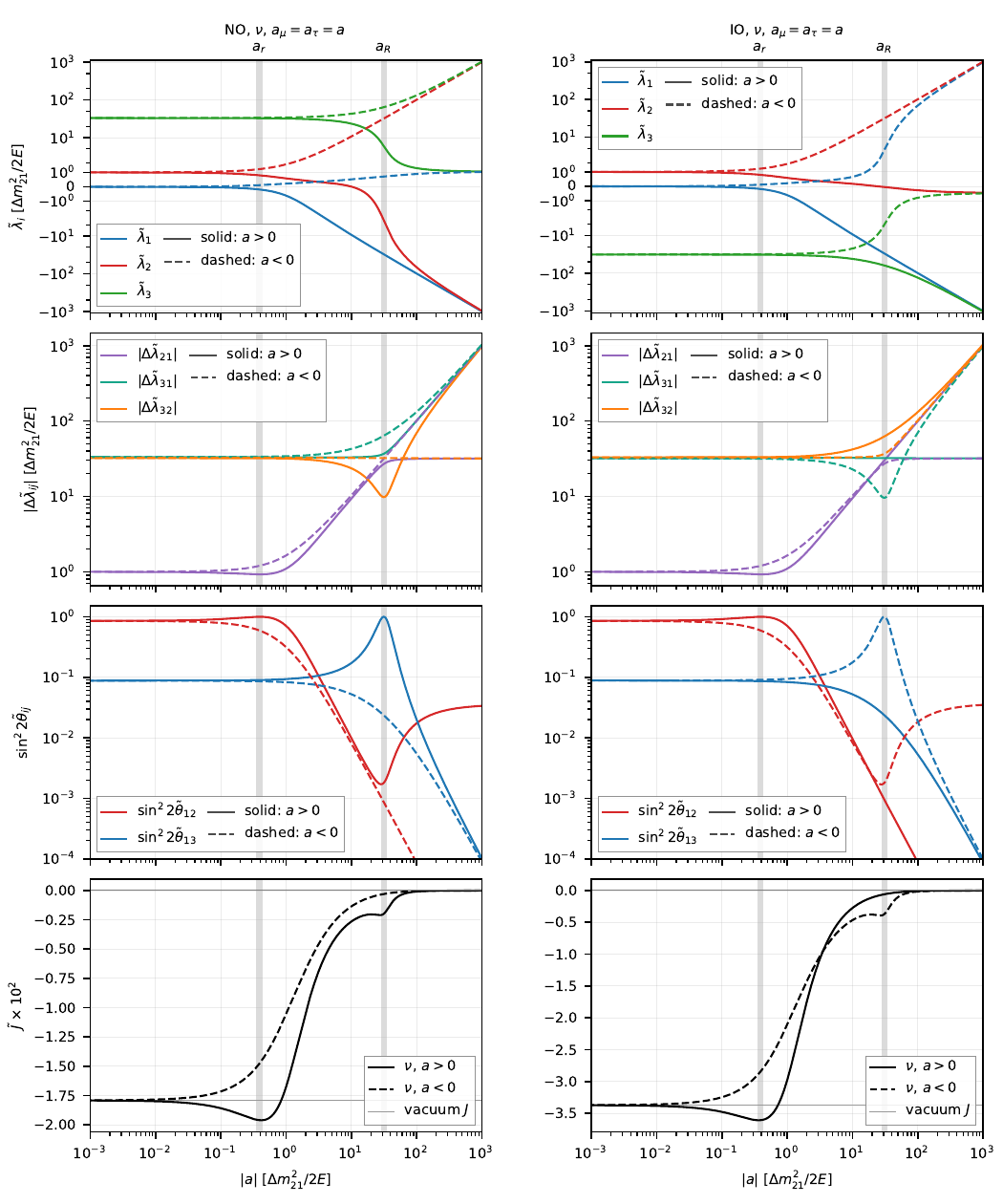}
\caption{Ordinary matter, $a = a_\mu = a_\tau$, for NO (left) and IO (right), neutrinos, NuFIT 6.1. From top to bottom: eigenvalues $\lambda_i$, level gaps $\lvert\lambda_i - \lambda_j\rvert$, mixing amplitudes $\sin^2 2\tilde\theta_{12}$ and $\sin^2 2\tilde\theta_{13}$, and $\tilde J$, against $\lvert a\rvert$. Solid lines: $a > 0$; dashed lines: $a < 0$. By property (ii) of Sec.~\ref{sec:symmetries}, the dashed curves also give antineutrinos at $a > 0$ for the CP-even quantities, while $\tilde J$ changes sign. Gray bands mark $\lvert a_r\rvert$ and $\lvert a_R\rvert$; in IO the high resonance appears on the dashed curve, since $a_R < 0$ for neutrinos. The gray line in the bottom panels is the vacuum value of $J$.}
\label{fig:diagonal}
\end{figure}

Figure~\ref{fig:diagonal} shows the effective properties along the diagonal $a_\mu = a_\tau = a$, which reproduces the standard three-flavor MSW effect and serves as reference for the rest of the plane. Two resonances appear. The low resonance, at $a_r = 0.3913$ (NO) and $0.3912$ (IO), maximizes $\sin^2 2\tilde\theta_{12}$ and minimizes $\Delta\tilde m^2_{21}$ for neutrinos in either ordering. The high resonance maximizes $\sin^2 2\tilde\theta_{13}$; it lies at $a_R = 31.52 = 0.991\,\alpha\cos 2\theta_{13}$ for neutrinos in NO, and at $a_R = -30.79$ in IO, that is, for antineutrinos at $a = 30.79$. Beyond the high resonance, mixing is suppressed and the eigenvalues approach their asymptotes, $\lambda \simeq 0, -a, -a$ shifted by the vacuum terms. The effective Jarlskog invariant has a resonant extremum near $a_r$, $\tilde J = -0.0196$ at $a = 0.417$ (NO; vacuum $J = -0.0179$) and $\tilde J = -0.0361$ at $a = 0.366$ (IO; vacuum $J = -0.0337$), and vanishes for $\lvert a\rvert \gg \lvert a_R\rvert$, in agreement with Eq.~\eqref{eq:naumov}. These curves agree with the exact closed-form solutions for ordinary matter~\cite{Zaglauer:1988gz,Kimura:2002wd} to $3\times10^{-10}$ or better (Appendix~\ref{app:validation}).

\subsection{Maps over the plane}

\begin{figure*}[t]
\includegraphics[width=\textwidth]{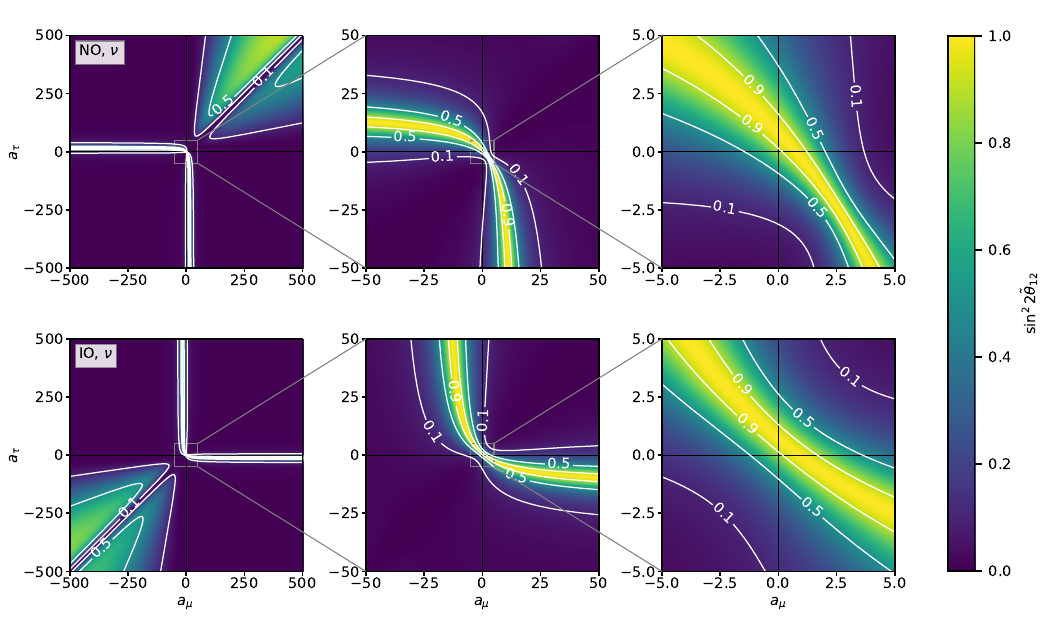}
\caption{Effective mixing amplitude $\sin^2 2\tilde\theta_{12}$ as a function of $(a_\mu, a_\tau)$, for NO (top) and IO (bottom), neutrinos, in three windows: $[-500, 500]^2$, $[-50, 50]^2$ and $[-5, 5]^2$; gray squares mark the next window. Solid white lines: level curves of $\sin^2 2\tilde\theta_{12}$. Antineutrinos follow by property (ii).}
\label{fig:th12}
\end{figure*}

\begin{figure*}[t]
\includegraphics[width=\textwidth]{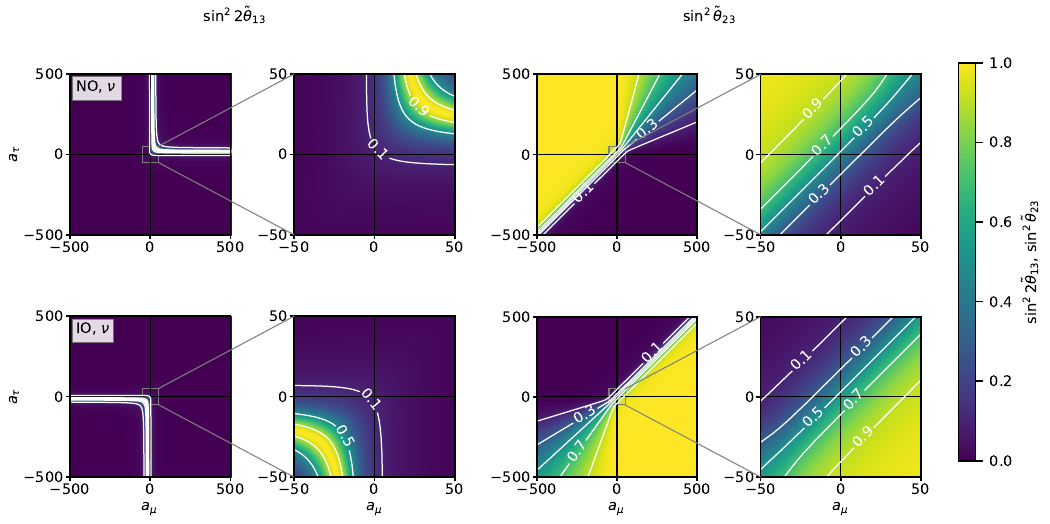}
\caption{Effective $\sin^2 2\tilde\theta_{13}$ (left pair) and $\sin^2\tilde\theta_{23}$ (right pair) as functions of $(a_\mu, a_\tau)$, for NO (top) and IO (bottom), neutrinos, in the windows $[-500, 500]^2$ and $[-50, 50]^2$, with level curves as in Fig.~\ref{fig:th12}. Unlike $\sin^2 2\tilde\theta_{23}$, $\sin^2\tilde\theta_{23}$ shows the octant; its level curve $1/2$ separates the two.}
\label{fig:th13th23}
\end{figure*}

\begin{figure*}[t]
\includegraphics[width=\textwidth]{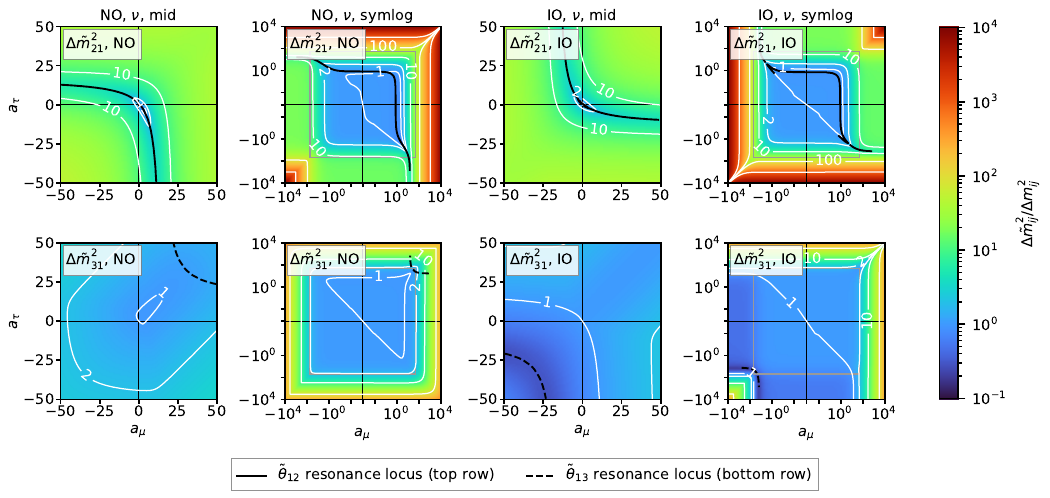}
\caption{Effective splittings $\Delta\tilde m^2_{21}/\Delta m^2_{21}$ (top) and $\Delta\tilde m^2_{31}/\Delta m^2_{31}$ (bottom) as functions of $(a_\mu, a_\tau)$, for NO and IO, neutrinos, in the window $[-50, 50]^2$ and on the symmetric-logarithmic grid up to $\lvert a_\ell\rvert = 10^4$ (gray squares mark the linear window). Logarithmic color scale, with white level curves. Black lines: resonance loci of $\sin^2 2\tilde\theta_{12}$ (solid) and $\sin^2 2\tilde\theta_{13}$ (dashed).}
\label{fig:splittings}
\end{figure*}

\begin{figure}[t]
\includegraphics[width=\columnwidth]{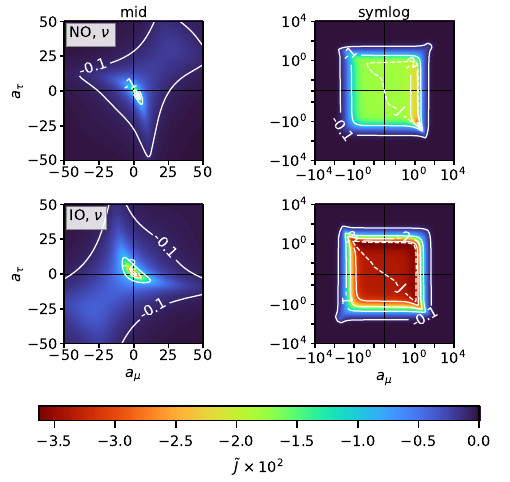}
\caption{Effective Jarlskog invariant, $\tilde J\times10^2$, as a function of $(a_\mu, a_\tau)$, for NO (top) and IO (bottom), neutrinos, in the window $[-50, 50]^2$ (left) and on the symmetric-logarithmic grid (right), on a common linear scale for both orderings. White curves: levels $-3, -2, -1, -0.1$; dashed: the vacuum value $J$ of each ordering.}
\label{fig:jcp}
\end{figure}

Figures~\ref{fig:th12}--\ref{fig:jcp} extend the diagonal to the full plane. Far from the origin, $\lvert a_\mu\rvert, \lvert a_\tau\rvert \gg \lvert\alpha\rvert$, the potential dominates, the eigenvalues track $0$, $-a_\mu$ and $-a_\tau$, and mixing is suppressed except where two of these nearly coincide. This happens along three valleys: $a_\mu \approx 0$, where the electron and muon levels stay close; $a_\tau \approx 0$, where the electron and tau levels do; and the diagonal $a_\mu \approx a_\tau$, where the muon and tau levels do. The large-scale panels of Figs.~\ref{fig:th12}--\ref{fig:splittings} are organized by these valleys, while the small-scale panels show how the two resonances of the diagonal continue into the plane.

The resonance loci, defined as the ridges of maximal $\sin^2 2\tilde\theta_{12}$ and $\sin^2 2\tilde\theta_{13}$, have a simple large-distance structure. When one potential is much larger than all other scales, its flavor decouples and the remaining two flavors form a two-level system whose vacuum part is the corresponding $2\times2$ block of $\mathcal{M} \equiv U\,\mathrm{diag}(0, 1, \alpha)\,U^\dagger$. That system resonates when its diagonal elements coincide. Hence, for $\lvert a_\tau\rvert \to \infty$ the loci approach the line $a_\mu = a^\infty_\mu$, and for $\lvert a_\mu\rvert \to \infty$ the line $a_\tau = a^\infty_\tau$, with
\begin{equation}
a^\infty_\mu = \mathcal{M}_{\mu\mu} - \mathcal{M}_{ee}, \qquad
a^\infty_\tau = \mathcal{M}_{\tau\tau} - \mathcal{M}_{ee} .
\label{eq:asymptotes}
\end{equation}
For NuFIT 6.1 these are $a^\infty_\mu = 14.68$ and $a^\infty_\tau = 16.48$ (NO), and $-16.44$ and $-13.24$ (IO), in agreement with the loci traced numerically up to $\lvert a\rvert = 10^6$, which approach these lines as $1/\lvert a\rvert$. Which effective angle resonates depends on the sign of the large potential, since it decides whether the decoupled level lies above or below the remaining pair: for neutrinos in NO, the branches toward $a_\tau \to -\infty$ and $a_\mu \to -\infty$ belong to $\tilde\theta_{12}$, and those toward $a_\tau \to +\infty$ and $a_\mu \to +\infty$ to $\tilde\theta_{13}$. The difference $a^\infty_\tau - a^\infty_\mu = \mathcal{M}_{\tau\tau} - \mathcal{M}_{\mu\mu}$, equal to 1.80 (NO) and 3.20 (IO), vanishes for a $\mu$--$\tau$-symmetric vacuum and changes sign under the interchange of Eq.~\eqref{eq:covariance}; it is the large-distance trace of the asymmetry discussed in Sec.~\ref{sec:delta}.

Figure~\ref{fig:th12} shows how the low resonance of the diagonal extends into the plane. Near the origin the $\tilde\theta_{12}$ locus is a nearly straight band across the diagonal, through $a_\mu = a_\tau = a_r$. It crosses the positive axes at $a_\mu = 0.733$ and $a_\tau = 0.817$ (NO), and at $a_\mu = 0.889$ and $a_\tau = 0.716$ (IO), and does not reach the negative half-axes for $\lvert a\rvert \le 10^4$. These crossings have a transparent origin. For small potentials only the electron row and the $\mu$--$\tau$ combination that mixes with it in vacuum take part in the solar resonance, and in the basis rotated by $R^{[23]}$ that combination feels the potential $c^2_{23}a_\mu + s^2_{23}a_\tau$. The resonance condition $c^2_{23}a_\mu + s^2_{23}a_\tau \simeq a_r$ places the crossings at $a_r/c^2_{23}$ and $a_r/s^2_{23}$, within about 2\% of the computed values, and their ratio near $\tan^2\theta_{23}$: the crossing on the $a_\mu$ axis comes first in the lower octant (NO best fit) and second in the upper one (IO). Away from the origin the band bends into the two $\tilde\theta_{12}$ branches of Eq.~\eqref{eq:asymptotes}, which for neutrinos in NO run toward negative $a_\tau$ and negative $a_\mu$. In IO the pattern is reflected through the anti-diagonal. On the large scale, a broad region of sizable $\sin^2 2\tilde\theta_{12}$ opens on both sides of the diagonal valley beyond the high resonance ($a \gg a_R$ in NO, $a \ll a_R$ in IO). There the electron flavor sits almost entirely in one effective state, and $\sin^2 2\tilde\theta_{12}$, a ratio of two small quantities in Eq.~\eqref{eq:amplitudes}, describes how its small remainder is shared between the other two; it does not signal strong electron mixing.

The high resonance of the diagonal continues into an L-shaped band (Fig.~\ref{fig:th13th23}, left). For neutrinos in NO it passes through $a_\mu = a_\tau = a_R$ and runs toward large positive $a_\tau$ along $a_\mu \simeq a^\infty_\mu$ and toward large positive $a_\mu$ along $a_\tau \simeq a^\infty_\tau$; in IO the band lies in the third quadrant, around $a_\mu = a_\tau = a_R < 0$. The $\tilde\theta_{13}$ locus crosses neither axis for $\lvert a\rvert \le 10^4$. The $\tilde\theta_{12}$ and $\tilde\theta_{13}$ loci therefore share the asymptotic lines of Eq.~\eqref{eq:asymptotes}, occupying their opposite ends. Near the origin, $\sin^2 2\tilde\theta_{13}$ departs only slowly from its vacuum value $0.088$ (NO); the high resonance is a feature of potentials of order $\lvert\alpha\rvert$.
The effective octant (Fig.~\ref{fig:th13th23}, right) is set mainly by the sign of $a_\tau - a_\mu$. Far from the diagonal, the $\mu$ and $\tau$ levels separate and $\tilde\nu_3$ becomes nearly a flavor state: for NO, where $\tilde\nu_3$ is the highest level, it is $\nu_\mu$ when $a_\tau > a_\mu$ and $\nu_\tau$ when $a_\tau < a_\mu$, so that $\sin^2\tilde\theta_{23} \to 1$ and $\to 0$, respectively; for IO, where $\tilde\nu_3$ is the lowest level, the roles are reversed. The line of maximal effective mixing, $\sin^2\tilde\theta_{23} = 1/2$, runs parallel to the diagonal at a small offset, crossing the axes at $a_\tau - a_\mu \simeq 1.96$ (NO) and $3.26$ (IO). The vacuum octant therefore survives only within a band of width of order unity in $a_\tau - a_\mu$ around the ordinary-matter line, and a modest difference between the $\mu$ and $\tau$ potentials suffices to reverse it: for the NuFIT 6.1 best fits, the lower octant (NO) becomes upper for $a_\tau - a_\mu \gtrsim 2$, and the upper octant (IO) becomes lower for $a_\tau - a_\mu \gtrsim 3$. On the large scale the band stays narrow on the side of the diagonal opposite to the high resonance ($a < 0$ for NO) and fans out beyond it.

The effective splittings (Fig.~\ref{fig:splittings}) grow linearly with the potentials far from the origin, except along the valleys of near-degenerate levels. The minimum of $\Delta\tilde m^2_{21}$ follows the $\tilde\theta_{12}$ locus on the diagonal, as in two-flavor MSW, but the two separate off the diagonal: the valley of minimal $\Delta\tilde m^2_{21}$ crosses the positive axes at $a_\mu \simeq 1.1$ and $a_\tau \simeq 0.25$ (NO), to within one grid cell, while the amplitude ridge crosses them at 0.733 and 0.817. In three flavors the condition of maximal mixing and that of minimal level gap are no longer equivalent once the potential matrix is not aligned with a single flavor, and the two loci must be distinguished when the plane is used to locate resonant conversion. The splitting $\Delta\tilde m^2_{31}$ departs appreciably from its vacuum value only for potentials of order $\lvert\alpha\rvert$, where it reaches its minimum along the $\tilde\theta_{13}$ locus.

By Eq.~\eqref{eq:naumov}, $\tilde J$ is fixed by the product of the effective level gaps, so its map (Fig.~\ref{fig:jcp}) follows from Fig.~\ref{fig:splittings}. Near the origin it keeps close to its vacuum value. It exceeds that value only in a small region around the low resonance, where $\Delta\tilde m^2_{21}$ is smallest: $0 \lesssim a_\mu \lesssim 4.6$ and $-6.1 \lesssim a_\tau \lesssim 0.9$ for NO, 0.15\% of the window $[-50, 50]^2$, where $\tilde J$ reaches $-0.0355$ at $(a_\mu, a_\tau) \simeq (2.6, -2.5)$. This is twice the vacuum value and nearly twice the extremum on the diagonal, so the strongest effective CP violation in the plane lies off the ordinary-matter line. For IO the region is smaller, $-1.3 \lesssim a_\mu \lesssim 1.4$ and $-0.4 \lesssim a_\tau \lesssim 1.8$, and the extremum, $-0.0363$ at $(0, 0.63)$, exceeds the vacuum value by only 8\%. Away from the origin $\tilde J$ falls as the gaps grow: $\lvert\tilde J\rvert < 0.1\lvert J\rvert$ on 87\% of the points where either potential exceeds 10 in magnitude, on 97\% of those where either exceeds 30, and at every point where either exceeds about 40, in both orderings. Effective CP violation therefore survives only while both potentials stay below a few tens, whatever their ratio. On the common scale of Fig.~\ref{fig:jcp}, the IO map is the deeper one over most of the region near the origin, since its vacuum value, set by $\delta \simeq 3\pi/2$, is nearly twice that of NO. The matter enhancement works the other way, a factor of two in NO against 8\% in IO, so that the two orderings reach similar extremes, $-0.0355$ and $-0.0363$.

\section{Where \texorpdfstring{$\delta$}{delta} acts}
\label{sec:delta}

\begin{figure*}[t]
\includegraphics[width=\textwidth]{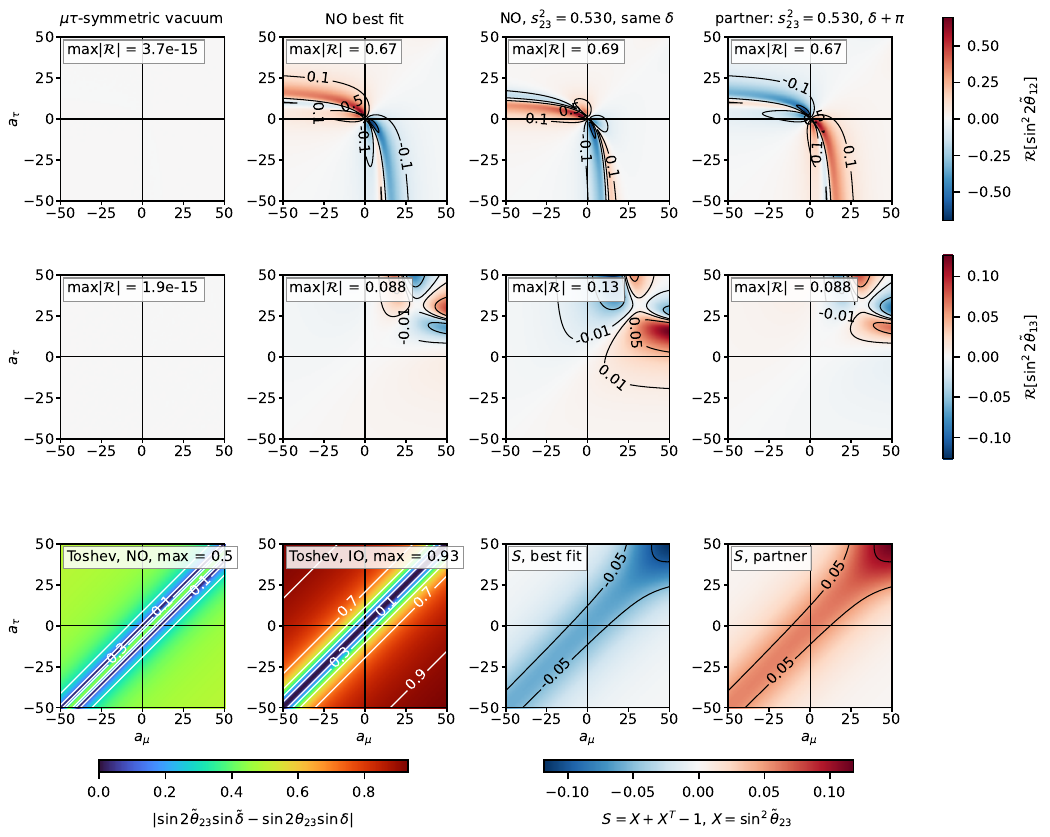}
\caption{Reflection asymmetry $\mathcal{R}_X$ of Eq.~\eqref{eq:RX} for $X = \sin^2 2\tilde\theta_{12}$ and $\sin^2 2\tilde\theta_{13}$, for a $\mu$--$\tau$-symmetric vacuum (left, zero to rounding), the NuFIT 6.1 NO best fit, the same fit with $s^2_{23} = 0.530$ and unchanged $\delta$, and its covariance partner $(\pi/2 - \theta_{23}, \delta + \pi)$ (left to right). Neutrinos, window $[-50, 50]^2$. Bottom row: residual of the Toshev relation for the NO and IO best fits, and $S = X + X^{T} - 1$ for $X = \sin^2\tilde\theta_{23}$ for the NO best fit and its partner.}
\label{fig:mutau}
\end{figure*}

On the ordinary-matter diagonal, the eigenvalues and the electron row of the effective mixing matrix are blind to the vacuum phase $\delta$ [Sec.~\ref{sec:symmetries}, property (iv)]. Off the diagonal they are not. Figure~\ref{fig:mutau} shows the reflection asymmetry of Eq.~\eqref{eq:RX} for four vacua: a $\mu$--$\tau$-symmetric vacuum ($s^2_{23} = 0.5$, $\delta = \pi/2$, other parameters as in Table~\ref{tab:nufit}), for which $\mathcal{R}_X$ vanishes to $2\times10^{-14}$; the NuFIT 6.1 NO best fit; the same fit with $\theta_{23}$ moved to its octant mirror, $s^2_{23} = 0.530$, keeping $\delta$ fixed; and the covariance partner of the best fit. The octant mirror is not the covariance partner of Eq.~\eqref{eq:covariance}, which would also shift $\delta$ by $\pi$ and give exactly $-\mathcal{R}_X$; it isolates the effect of the octant alone. The partner itself is shown in the last column; its asymmetry is the exact opposite of that of the best fit, to $5\times10^{-15}$. For the best fit, $\lvert\mathcal{R}_X\rvert$ reaches 0.67 for $\sin^2 2\tilde\theta_{12}$ and 0.088 for $\sin^2 2\tilde\theta_{13}$ in the window $[-50, 50]^2$; for the octant mirror, 0.69 and 0.13. The asymmetry of $\sin^2 2\tilde\theta_{12}$ is concentrated along the two branches of its resonance locus, which approach the different lines $a_\mu = a^\infty_\mu$ and $a_\tau = a^\infty_\tau$ of Eq.~\eqref{eq:asymptotes} and are therefore not mirror images; that of $\sin^2 2\tilde\theta_{13}$ along the high resonance in the first quadrant. The bottom row shows the residual of the Toshev relation, $\lvert\sin 2\tilde\theta_{23}\sin\tilde\delta - \sin 2\theta_{23}\sin\delta\rvert$, which vanishes on the diagonal and grows away from it, up to 0.50 (NO) and 0.93 (IO) in the same window, and the symmetric combination $S = X + X^{T} - 1$ for $X = \sin^2\tilde\theta_{23}$, with $X^{T}$ the map reflected about the diagonal. By Eq.~\eqref{eq:covariance}, $S$ changes sign under the covariance, as the best fit and its partner show.

\begin{figure*}[t]
\includegraphics[width=\textwidth]{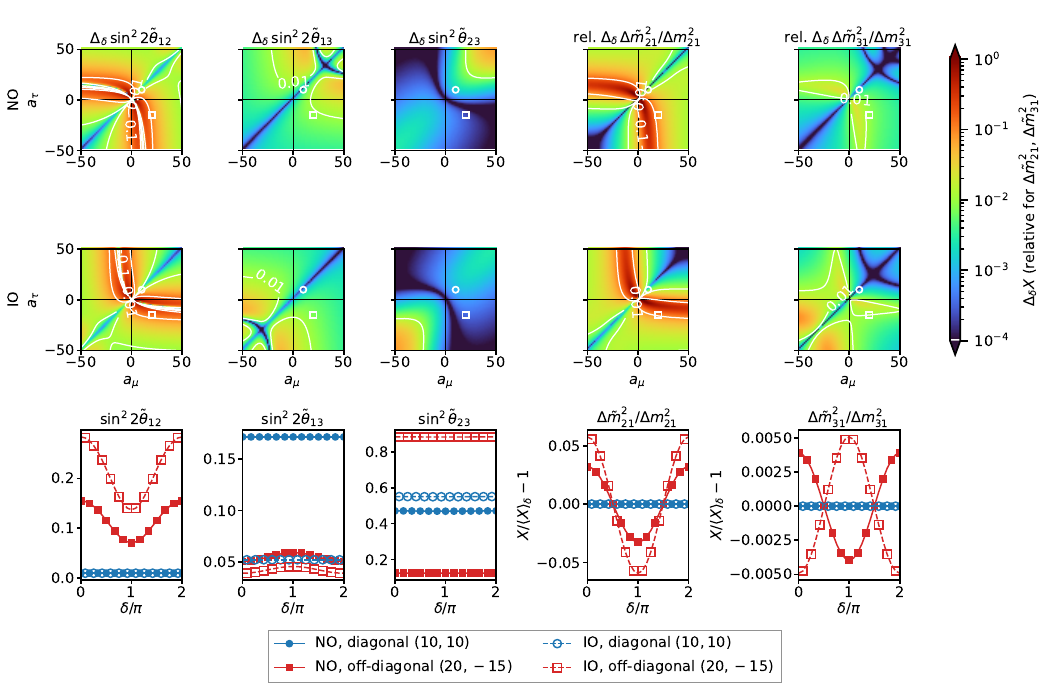}
\caption{Phase range $\Delta_{\delta} X$ of Eq.~\eqref{eq:phaserange} for $\sin^2 2\tilde\theta_{12}$, $\sin^2 2\tilde\theta_{13}$, $\sin^2\tilde\theta_{23}$, and relative ranges of $\Delta\tilde m^2_{21}$ and $\Delta\tilde m^2_{31}$, for NO (top) and IO (middle), neutrinos, window $[-50, 50]^2$, with contours at 0.01 and 0.1; 24 values of $\delta$. Bottom: $X(\delta)$ at the diagonal point $(10, 10)$ (circles, flat for the CP-even quantities built from the electron row) and at $(20, -15)$ (squares), solid for NO and dashed for IO; the splittings are shown as $X/\langle X\rangle_{\delta} - 1$.}
\label{fig:delta}
\end{figure*}

To quantify the role of the phase, each map is recomputed for 24 values of $\delta$ in $[0, 2\pi)$, and we define the phase range
\begin{equation}
\Delta_{\delta} X(a_\mu, a_\tau) = \max_{\delta} X - \min_{\delta} X .
\label{eq:phaserange}
\end{equation}
Figure~\ref{fig:delta} shows $\Delta_{\delta} X$ for the effective mixing amplitudes and splittings. By property (iv) it vanishes on the diagonal for all CP-even quantities except $\tilde\theta_{23}$. Over the window $[-50, 50]^2$ for neutrinos in NO, $\Delta_{\delta}\sin^2 2\tilde\theta_{12}$ exceeds 0.01 on 84\% of the plane and 0.1 on 18\%, with a maximum of 0.99; the relative range of $\Delta\tilde m^2_{21}$ exceeds 1\% on 76\% and 10\% on 16\%. The other quantities are less sensitive: $\Delta_{\delta}\sin^2 2\tilde\theta_{13}$ exceeds 0.01 on 25\% of the window (maximum 0.049), $\Delta_{\delta}\sin^2\tilde\theta_{23}$ on 8\% (maximum 0.068), and the relative range of $\Delta\tilde m^2_{31}$ exceeds 1\% on 12\% (maximum 2.7\%). The IO fractions are similar, except for $\Delta\tilde m^2_{31}$, which exceeds 1\% on 34\% of the window. The largest ranges lie along the branches of the $\tilde\theta_{12}$ resonance locus, close to the origin. For instance, at $(a_\mu, a_\tau) = (20, -15)$, near the $\tilde\theta_{12}$ branch, $\sin^2 2\tilde\theta_{12}$ ranges from 0.071 at $\delta = \pi$ to 0.155 at $\delta = 0$ (NO), and from 0.137 to 0.283 (IO), while at the diagonal point $(10, 10)$ it does not change. Over the larger window $[-500, 500]^2$ the fractions drop, to 30\% and 18\% for $\sin^2 2\tilde\theta_{12}$ (NO), as most of that window lies where mixing is suppressed.

The linear form of Eq.~\eqref{eq:linear}, fitted node by node to maps with $s^2_{23} = 0.435$, 0.470, 0.530 and 0.584 at the best-fit $\delta$ and to the 24-value scan in $\delta$ at $s^2_{23} = 0.470$, reproduces $\mathcal{R}_X$ to within 10\% of its local maximum on 96\% of the window for $\sin^2 2\tilde\theta_{12}$ and on more than 99.9\% for the other quantities. A cross term $c^X_3\,(s^2_{23} - \tfrac12)\cos\delta$ is needed on only 0.4\% of the nodes for $\sin^2 2\tilde\theta_{12}$, and is not constrained by the present scans. To first order, then, the octant and $\cos\delta$ act on the maps independently, each through its own coefficient map.

These results identify which media can carry information on $\delta$ into their flavor evolution: those whose rays or trajectories cross the regions of large $\Delta_{\delta} X$. Ordinary matter, confined to the diagonal, cannot do so through the eigenvalues or the electron-flavor mixing. Media with $a_\mu \ne a_\tau$, such as the muon-bearing plasma below 20~MeV~\cite{Tran:2026muon,Froustey:2026cla} or muonized supernova cores~\cite{Bollig:2017lki}, can. The maps also say where to look: a ray from the origin near the diagonal stays in the region of small $\Delta_{\delta} X$, while backgrounds in which one flavor potential approaches the value of Eq.~\eqref{eq:asymptotes} and the other has opposite sign sit on the $\tilde\theta_{12}$ branches, where the phase changes the effective mixing by tens of percent. Since $\tilde J$ is suppressed once either potential exceeds a few tens, the CP-odd effects of such media are small; it is through the CP-even quantities, via $\cos\delta$, that the phase acts there.

\section{Conclusions}
\label{sec:conclusions}

We have mapped the effective squared-mass splittings, mixing amplitudes and CP violation of three-flavor neutrinos over the full plane of constant flavor-diagonal potentials, using the sequential Jacobi diagonalization to keep the PMNS labels of the eigensystem throughout. The maps extend the familiar ordinary-matter results, which live on a single line of the plane, to media in which the muon- and tau-flavor potentials are both sizable and different, the regime that analytic approaches with a single dominant potential do not reach.

The plane carries an exact $\mu$--$\tau$ interchange covariance, Eq.~\eqref{eq:covariance}, relating the map at $(a_\mu, a_\tau)$ for vacuum parameters $(\theta_{23}, \delta)$ to the map at $(a_\tau, a_\mu)$ for $(\pi/2 - \theta_{23}, \delta + \pi)$. It contains, as special cases, the invariance of $\mu$--$\tau$-symmetric mixing under ordinary matter and the $\delta$ independence of the eigenvalues and electron-row mixing on the ordinary-matter line. Its main consequence is that the asymmetry of every map about that line is controlled by the octant of $\theta_{23}$ and by $\cos\delta$, the two vacuum quantities that remain least constrained~\cite{Esteban:2024eli}. The same octant and phase information reappears far from the origin, where the resonance loci approach straight lines fixed in closed form by the vacuum Hamiltonian, Eq.~\eqref{eq:asymptotes}, and near it, where the crossings of the solar resonance with the axes are in the ratio of about $\tan^2\theta_{23}$. The phase-range maps show that $\delta$ changes $\sin^2 2\tilde\theta_{12}$ by more than 0.01 over most of the plane within $\lvert a_\ell\rvert \le 50$, and by more than 0.1 over about a fifth of it, concentrated along the branches of the solar resonance. Ordinary matter, confined to the one line where this sensitivity vanishes, is the exception rather than the rule.

The maps can be stored and reused for any constant medium that can be expressed as a point of the plane, and for slowly varying media as paths through it, as proposed when the method was introduced~\cite{Valdiviesso:2024sjd}. Their application to the early-Universe plasma, where muon potentials and thermal terms define such paths, and to supernova cores is the subject of a forthcoming study.

\section*{Data availability}
The data that support the findings of this article are not publicly available. The maps and derived quantities are available from the author upon reasonable request.

\begin{acknowledgments}
The author acknowledges funding from Funda\c{c}\~ao de Amparo \`a Pesquisa do Estado de Minas Gerais, FAPEMIG (grants No.~APQ-01439-14, APQ-00544-23 and APQ-01249-24).
The author used an AI assistant (Claude, Anthropic) to help search the literature for evidence supporting and challenging its claims, correct human-written text, run physics code on a schedule, and write analysis and plotting code. The author reviewed and verified all such content and takes full responsibility for the article.
\end{acknowledgments}

\appendix

\section{Validation}
\label{app:validation}

The computation was validated against exact results before producing the maps.

\paragraph{Two-flavor limit.} For $\theta_{13} = \theta_{23} = 0$ the tau flavor decouples, and the electron--muon block reduces to two-flavor MSW with $A \equiv a_\mu$:
\begin{align}
\sin^2 2\tilde\theta_{12} &= \frac{\sin^2 2\theta_{12}}{(\cos 2\theta_{12} - A)^2 + \sin^2 2\theta_{12}}, \nonumber\\
\lambda_2 - \lambda_1 &= \sqrt{(\cos 2\theta_{12} - A)^2 + \sin^2 2\theta_{12}} .
\label{eq:twoflavor}
\end{align}
Over 24001 points with $\lvert A\rvert \le 10^3$, both orderings, neutrinos and antineutrinos, the largest deviation from Eq.~\eqref{eq:twoflavor} is $6\times10^{-16}$, and the resonance is found at $A = \cos 2\theta_{12}$ to $2\times10^{-16}$.

\paragraph{Ordinary-matter diagonal.} The maps on $a_\mu = a_\tau$ agree with the two exact closed-form solutions available for ordinary matter~\cite{Zaglauer:1988gz,Kimura:2002wd} to $3\times10^{-13}$ in the eigenvalues, $3\times10^{-10}$ in $\sin^2 2\tilde\theta_{12}$, $2\times10^{-11}$ in $\sin^2\tilde\theta_{23}$, $10^{-13}$ in $\sin^2 2\tilde\theta_{13}$ and $6\times10^{-12}$ in $\tilde\delta$, over 4000 logarithmically spaced points and the 2001 diagonal points of the maps. The comparison requires one correction. In the earlier of the two, the trigonometric root of the characteristic cubic is printed with denominator $2\sqrt[3]{A^2 - 3B}$~\cite[Eq.~(24)]{Zaglauer:1988gz}; the correct denominator is $2\,(A^2 - 3B)^{3/2}$, as in the standard trigonometric solution and in the later work~\cite[Eq.~(50)]{Kimura:2002wd}. As printed, the argument of the arccosine leaves $[-1, 1]$ and the expression is undefined at every point tested. With this correction, and with the later solution as printed, both references agree with the maps to the precision quoted.

\paragraph{General eigenvalues.} Over $10^4$ random points of the plane, the eigenvalues agree with the closed-form solution of the characteristic cubic for general flavor-diagonal potentials~\cite{Kneller:2009vd} to $3\times10^{-15}$ for both orderings, neutrinos and antineutrinos, with no disagreement in the assignment of the roots.

\paragraph{Invariants.} The relative residual of Eq.~\eqref{eq:naumov} stays below $1.2\times10^{-11}$ over the linear windows and below $3\times10^{-9}$ on the logarithmic grids, where it is largest at $\lvert a_\ell\rvert \sim 10^4$. The growth is that of rounding: the precision $\varepsilon$ is relative to the norm of $\tilde H_f$, which grows with $\lvert a_\ell\rvert$, while the right-hand side of Eq.~\eqref{eq:naumov} is fixed. Measured in units of $\varepsilon\,\lVert\tilde H_f\rVert_2$, the residual never exceeds 2.9 at any point of any map. The Toshev relation holds on the diagonal to $1.5\times10^{-14}$ and fails off it, as expected.

\paragraph{Symmetries.} Eq.~\eqref{eq:covariance} holds to $6\times10^{-15}$ over $10^4$ random points for both orderings, neutrinos and antineutrinos, for the eigenvalues and the moduli of $\tilde U$; $\sin^2\tilde\theta_{23} \to 1 - \sin^2\tilde\theta_{23}$ holds to $1.1\times10^{-14}$, $\tilde J \to -\tilde J$ to $1.5\times10^{-16}$, and $\tilde\delta \to \tilde\delta + \pi$ to $4\times10^{-13}$. On the diagonal, the spread of $\lambda_i$, $\sin^2 2\tilde\theta_{12}$ and $\sin^2 2\tilde\theta_{13}$ over 24 values of $\delta$ and four values of $s^2_{23}$ is below $9\times10^{-15}$.

\begin{figure}[t]
\includegraphics[width=\columnwidth]{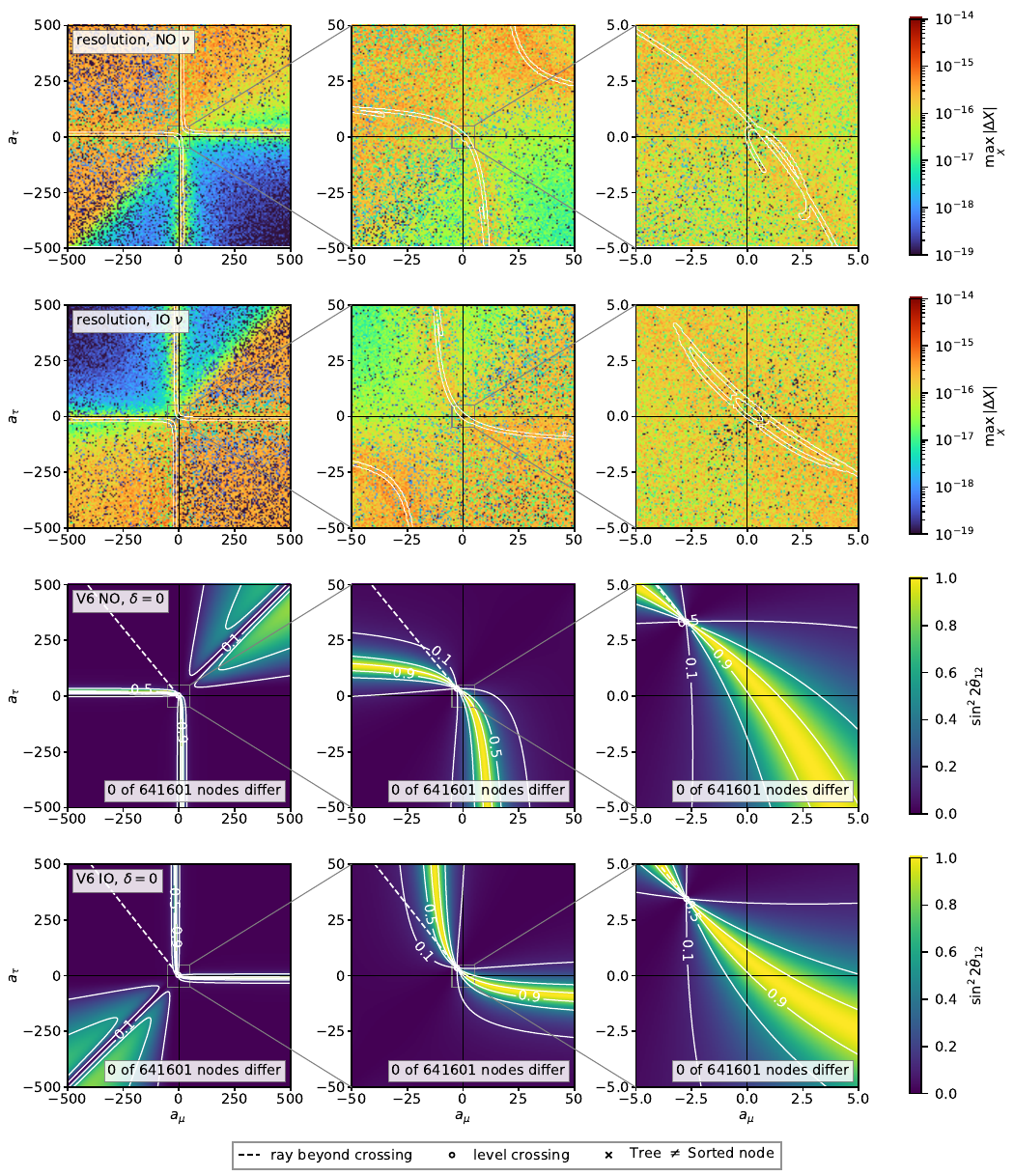}
\caption{Top two rows: largest difference over observables between maps at $401^2$ and $801^2$ points, on common points, NO and IO, in the three linear windows; white contours mark the resonance bands. Bottom two rows: $\sin^2 2\tilde\theta_{12}$ for a CP-conserving vacuum ($\delta = 0$), with the level crossing (circle) and the ray beyond it (dashed) on which transported and value-sorted orderings would differ; no grid point lies on it.}
\label{fig:validation}
\end{figure}

\paragraph{Ordering.} For $J \ne 0$ the transported ordering equals the ordering by value at every node, as Eq.~\eqref{eq:naumov} requires. Over all maps of this work the two agree to $2\times10^{-15}$. At $\delta = 0$, levels 1 and 2 cross at the isolated point $(a_\mu, a_\tau) = (-2.744, 3.342)$ (NO) and $(-2.731, 3.453)$ (IO). Transport along rays from the origin keeps the PMNS labels through the crossing, so the transported and value-sorted orderings differ only on the ray beyond it. No grid point lies on that ray, and none of the $801^2$ points differs (Fig.~\ref{fig:validation}).

\paragraph{Resolution.} Since each point is diagonalized independently and the transport fixes only labels, the value at a point does not depend on the grid: maps at $401^2$ and $801^2$ points agree to $2\times10^{-15}$ on their common points. Grid resolution affects only interpolation between points, which is relevant near the narrow resonance bands of the largest windows.

\bibliography{mswmap}

\end{document}